\documentclass[a4paper,oneside,nofootinbib,11pt]{article}% use larger type; default would be 10pt 

\usepackage[utf8]{inputenc} % set input encoding (not needed with XeLaTeX)
\usepackage{mathrsfs} % to use scr mathematical symbols (script) 
\usepackage{amsmath, amssymb,amsthm,dsfont,graphicx,mathtools,multirow,rotating,placeins,verbatim}

\usepackage{geometry} % to change the page dimensions
\usepackage{amsmath,amsfonts,amssymb,latexsym,theorem,mathrsfs,latexsym,cite,setspace,
comment,multirow}

\usepackage{graphicx} % support the \includegraphics command and options
\usepackage{graphics, xcolor} 
\usepackage{etex}

\usepackage{scalerel,amssymb}

\usepackage{booktabs} % for much better looking tables
\usepackage{color}
\usepackage{array} % for better arrays (eg matrices) in maths
\usepackage{paralist} % very flexible & customisable lists (eg. enumerate/itemize, etc.)
\usepackage{verbatim} % adds environment for commenting out blocks of text & for better verbatim
\usepackage{subfig} % make it possible to include more than one captioned figure/table in a single float
\usepackage{bm}
\usepackage{fancyhdr} % This should be set AFTER setting up the page geometry
\usepackage{sectsty}
\allsectionsfont{\sffamily\mdseries\upshape} % (See the fntguide.pdf for font help)
\usepackage[nottoc,notlof,notlot]{tocbibind} % Put the bibliography in the ToC
\usepackage[titles,subfigure]{tocloft} % Alter the style of the Table of Contents

\usepackage{amsmath}

\usepackage[numbers,sort&compress]{natbib}
\usepackage{bbding} 
\usepackage{graphics,xcolor}
\usepackage[colorlinks=true, pdfstartview=FitV, linkcolor=blue, citecolor=blue, urlcolor=blue]{hyperref}

\usepackage{authblk}

\newcommand{\borange}{\begin{orangetext}}
 \newcommand{\eorange}{\end{orangetext}}

\DeclareMathOperator{\sech}{sech}

\numberwithin{equation}{section}

\let\ssection=\section
\renewcommand{\section}{\setcounter{equation}{0}\ssection}

\title{Gravitational Memory from Quantum Mechanics: \\ Generalized Scarf
  profiles with exact solutions}

\author[1,2\thanks{balog.janos@wigner.hu}]{J.~Balog}
\author[2\thanks{mahmut.elbistan@bilgi.edu.tr}]{M.~Elbistan}
\author[2,3\thanks{horvathy@univ-tours.fr}]{P.~A.~Horvathy}
\author[4\thanks{mustafa.mullahasanoglu@std.bogazici.edu.tr}]{M.~Mullahasanoglu}
\author[2,5\thanks{zhangpm5@mail.sysu.edu.cn}]{P.-M.~Zhang}
\affil[1]{Holographic QFT Group, Institute for Particle and Nuclear Physics, HUN-REN Wigner Research Centre for Physics, H-1525 Budapest 114, P.O.B. 49, Hungary}
\affil[2]{İstanbul Bilgi University, Department of Energy Systems Engineering, 34060 Eyüpsultan, İstanbul, Türkiye}
\affil[3]{Institut Denis-Poisson CNRS/UMR 7013, Université de Tours, Université d'Orléans, Parc de Grammont, 37200 Tours, France}
\affil[4]{Department of Physics, Boğaziçi University, 34342 Bebek, İstanbul, Türkiye}
\affil[5]{School of Physics and Astronomy, Sun Yat-sen University, Zhuhai 519082, China}
\date{}

\begin{document}

\maketitle

\begin{abstract}

New $3+1$ dimensional gravitational wave profiles based on the Scarf II superpotential are built.  Previous examples of Pöschl-Teller and Scarf gravitational waves are particular cases of the new models. We show that profiles in the Scarf II class admit a displacement memory effect for both transverse directions. The geodesics with memory effect are identified as the half-bound states of the associated quantum mechanical potential. A compact formula for the displacement memory effect is generated from the asymptotic values of the superpotential. The nodes of the wave function are shown to be the half-waves of the previous studies.  

\end{abstract}

\newpage

\tableofcontents

\newpage

\section{Introduction}

Early suggestions to detect gravitational waves (GWs) included what is now referred to as the Memory Effect, which amounts to observing the displacement of particles hit by a passing gravitational wave \cite{BraGri, BraTho, Favata}. 

Originally \cite{Ehlers:1962zz} it was argued that after the passing of the wave the particles fly apart with constant velocities. This is the
Velocity Memory Effect (VM).

Later Zel'dovich and Polnarev suggested \cite{Zeldovich:1974gvh} 
that the flyby of two galaxies might yield pure
Displacement Memory Effect (DM)~:  the
particles are ultimately only displaced from their original position. Their prediction was confirmed recently
\cite{Zhang:2024uyp} by precise numerical analysis showing that DM is indeed possible by fine-tuning the strength of the gravitational wave. Later, many examples of DM were worked out numerically, semi-analytically and analytically \cite{Zhang:2024tey,Zhang:2025lxs,BenAchour:2024ucn,Klisch,ZhaoCao,CarneiroI}.

The analytical result refers to the case when the wave profile is represented by the P\"oschl-Teller \cite{PTeller, Pod98, Chakra} or by the Scarf potential \cite{Scarfpot, Kirchbach, Zhang:2025lxs}. The solution of the Scarf case is rather technical and requires knowledge of the Nikiforov-Uvarov method
\cite{Zhang:2025lxs}. An elegant solution was given in
\cite{Catak:2025vht} using Supersymmetric Quantum Mechanics, SUSY QM \cite{Dutt:1986va, Cooper94, Khare04}.

In most previous examples, DM was demonstrated in only one of the
two transverse directions. Since the other transverse component
exhibited VM, strictly speaking, these examples did not realize
full DM in the physical sense. The only exception was the Scarf
potential, whose antisymmetry ensures that the two transverse
problems are related by a simple reflection. Consequently,
the occurrence of DM in one direction implies its occurrence
in the other.

In this paper, we generalize the methods of \cite{Catak:2025vht}
to construct novel examples of GWs exhibiting DM in both
transverse directions in $(3+1)$-dimensional spacetime.
The corresponding profiles are generated from the same
superpotential underlying the factorization of the hyperbolic
Scarf II potential \cite{Scarfpot, Dutt:1986va, Kirchbach}.
The new profiles generalize their P\"oschl--Teller and Scarf
predecessors and, in contrast to them, possess no definite
parity.

We will show that half-bound states, which are excluded from
the physical Hilbert space of QM because of their
non-normalizability, give rise to precisely the desired DM
geodesics in the GW setting. The DM solutions in both transverse
directions are obtained analytically using supersymmetric
(SUSY) methods. Remarkably, SUSY QM also enables us to determine
the magnitude of DM directly from the asymptotic behavior of
the superpotential, without having to solve the full geodesic
equations.

The paper is organized as follows. In the next section, we review the geodesic equations in a $3+1$ dimensional GW.  In Section \ref{TransQM}, we focus on the main problem of transverse motion and its relation to QM. We lay out the factorizable Hamiltonians and basic elements of SUSY methods in Section \ref{SUSYDM}. We present our new $3+1$ dimensional GW profiles admitting DM in Section \ref{newGW}. The same section also contains a recursion relation to generate related geodesics analytically and a compact formula giving DM even without actual computation of the geodesics. We summarize our results in section \ref{conc}. In Appendix \ref{app1}, we solve the shape invariance condition through the associated Riccati equation, while in Appendix \ref{app2} we match the half-wave observation in previous studies with the nodes of half-bound states in QM.

\section{Particles moving in a linearly polarized GW}

\subsection{Geodesics}

\noindent We begin with the description of our main physical problem. A short pulse
gravitational wave is hitting a cloud of dust particles, which are originally
at rest. After the wave has passed, as explained above, the particles typically
fly apart with constant velocities. Exceptionally, however, the particles
come to a standstill after having been set in motion by the passing wave.
These special DM cases are the subject of this paper.

A linearly polarized gravitational wave is a vacuum solution
of Einstein equations which, in standard coordinates ($U, V$ 
$X^i$), is given as
\begin{equation}
\label{genplane}
{\rm d}s^2=H(U,X^i){\rm d}U^2+2{\rm d}U{\rm d}V+{\rm d}X^i{\rm d}X^i,   \quad    i=1,2 .
\end{equation}
The nontrivial part is the profile\footnote{The generic plane wave has a circular polarization
\begin{equation}
H(U,X^i) =-{\cal{A}}_{ij} X^i X^j ,
\end{equation} 
with
\begin{equation}
{{\cal A}}_{11}=-{\cal A}_{22}=-K(U),\qquad\quad {\cal A}_{12}={\cal A}_{21}=N(U).
\end{equation}
Here we discuss the case where
${\cal A}_{ij}$ is diagonal, $N(U)=0$. } of the wave 
\begin{equation}
\label{linpol}
H=K(U) \big( (X^1)^2 -(X^2)^2 \big).
\end{equation}

The dust particles move along geodesics defined by (\ref{genplane}). The
geodesic motion can be obtained by solving a classical mechanics problem with
Lagrangian 
\begin{equation}
L=H\dot U^2+2\dot U\dot V+\dot X^i\dot X^i.
\end{equation}
Here the dot refers to the derivative with respect to the variable $\tau$, which is the
proper time, up to rescaling. This rescaling ambiguity is a consequence of the
fact that the Lagrangian $L$ is homogeneous (second order) in the time
derivatives.

The Euler-Lagrange equations for $U$, $V$, $X^i$ are
\begin{equation}
\label{geodesic}
\begin{split}
\frac{{\rm d}}{{\rm d}\tau}&(2H\dot U+2\dot V)
=K^\prime(U)\dot U^2[(X^1)^2-(X^2)^2],\\
\ddot U&=0,\\
\ddot X^i&=\pm K(U) X^i \dot U^2.
\end{split}
\end{equation}
Due to the equations of motion, the Lagrangian is a conserved quantity,
\begin{equation}
L=-m^2={\rm const.}
\end{equation}  
being equal to the square of the relativistic mass $m^2$, which is the  Jacobi invariant. This constant could be
rescaled to 1, 0, or $-1$, according to whether the motion is time-like,
light-like, or space-like. We will fix the rescaling freedom differently and
will assume $m^2$ is positive since the dust particle trajectories cannot
be light-like or tachyonic.

The solutions for $U$ and $V$ in equations (\ref{geodesic}) are found as 
\begin{equation}
U=M\tau+U_o,
\label{eqU}
\end{equation}
\begin{equation}
V=-\frac{m^2\tau}{2M}-\frac{X^i\dot X^i}{2M}+V_o , 
\label{eqV}
\end{equation}
whereas for the transverse coordinates $X^i$ we still need to solve a time-dependent oscillator problem.

This solution contains 4 integration constants, $M$, $U_o$, $m^2$, $V_o$,
two of them arbitrary, $m^2\geq0$, and $M\not=0$.
The only nontrivial part is the solution for $V$, which can be verified by
taking its second $\tau$ derivative and using the transverse equations of
motion. 4 further constants parametrize the general solution for $X^1$, $X^2$.
In total, 8 constants of integration appear in the general solution,
corresponding to the fact that the geodesic equations treated as a
mechanical problem has four degrees of freedom.

In the following, we will also use physical coordinates $Z$, $T$ (which can be identified where
$H\to0$). The relations are
\begin{equation}
\label{phyZ}
U=T-Z,\qquad\quad V=-\frac{T+Z}{2},\qquad\quad 2{\rm d}U{\rm d}V={\rm d}Z^2-
{\rm d}T^2.        
\end{equation}
The physical meaning is that $X^1$, $X^2$, and $X^3=Z$ are space coordinates
and $T$ is the physical time coordinate.

\subsection{DM conditions}

The solution (\ref{eqU}) for $U$ is of the form of a linear reparametrization.
Therefore, we can get rid of the reparametrization ambiguity completely if we
change to parametrizing the solution by $U$. Denoting the derivative with
respect to $U$ by a prime, for $V$ we get
\begin{equation}
V=-\frac{m^2U}{2M^2}-\frac{1}{2}X^iX^{i\prime}+\tilde V_o,
\end{equation}
where the constant is modified to $\tilde V_o=V_o+\frac{m^2U_o}{2M^2}$.

Changing to physical coordinates (\ref{phyZ}) we have
\begin{equation}
T=\frac{U}{2}\left(1+\frac{m^2}{M^2}\right)+\frac{1}{2}X^iX^{i\prime}
-\tilde V_o,\qquad\quad
Z=-\frac{U}{2}\left(1-\frac{m^2}{M^2}\right)+\frac{1}{2}X^iX^{i\prime}
-\tilde V_o.
\end{equation}
It remains to solve 
\begin{equation}
(X^i)^{\prime\prime}(U)=\pm K(U)X^i(U)
\label{trans}
\end{equation}
for the transverse part, but this has no
closed-form solution in general.

We are interested in particular solutions with DM which satisfy asymptotic Neumann conditions 
\begin{equation}
\label{Neumann}
 \lim_{U\to-\infty}\frac{dX^i}{dU}
 =
 \lim_{U\to+\infty}\frac{dX^i}{dU}
 =0.
\end{equation}  

In our setup, the particles are initially at rest (at $U\to{-\infty}$). This is
not possible for massless particles ($m^2=0$) because massless particles must
always move at the speed of light. However, it is possible for massive
particles ($m^2>0$), if the integration constants are chosen to satisfy
\begin{equation}
m^2=M^2.
\end{equation}
In this case the third space coordinate is also asymptotically constant, 
\begin{equation}
\lim_{U\to{-\infty}}Z(U)=-\tilde V_o.
\end{equation}
For such solutions, 
\begin{equation}
T=U+R^\prime-\tilde V_o,\qquad\quad Z=R^\prime-\tilde V_o,\qquad\quad
R=\frac{X^iX^i}{4}.
\end{equation}

In the case of DM (\ref{Neumann}) for {\bf both} components\footnote{Only in this case since
if in either (or both) transverse directions we have VM, $R$ diverges
quadratically.} $R$ is asymptotically constant for $U\to\infty$ so
\begin{equation}
Z(\infty)=-\tilde V_o=Z(-\infty),
\end{equation}
and there is no longitudinal displacement at all.

%%%%%%%%%%%%%%%%%
%%%%%%%%%%%%%%%%%

\section{The transverse problem and relation to QM}
\label{TransQM}

Mathematically, the most challenging
part of the geodesic motion is the transversal part and precisely those coordinates determine the type of the memory effect. 

For our linearly polarized wave, the coupled two-by-two problem of transverse coordinates is reduced to two decoupled
Sturm-Liouville (SL) equations,
\begin{equation}
\label{trans12}
(X^1)^{\prime\prime}(U)=K(U)X^1(U),\qquad\quad
(X^2)^{\prime\prime}(U)=-K(U)X^2(U)
\end{equation}
with initial (asymptotic) condition 
\begin{equation}
X^i(-\infty)=X^i_{(-)},
\end{equation}
i.e., the particle is initially (before the wave arrives) at rest. After the wave
has passed, for $U\to+\infty$, the transverse coordinates generally behave as 
\begin{equation}
X^i(U)=X^i_{(+)}+V^i_{(+)}U
\end{equation}
asymptotically. Here we are interested in the very special case of vanishing
asymptotic velocity, $V^i_{(+)}=0$  (\ref{Neumann}). This special case is the gravitational
displacement memory (DM) effect: the transverse coordinates are asymptotically
constant not only initially, but also in the final state.

We have also seen in the previous section that transversal DM also implies
longitudinal DM. Actually, if we have a transversal DM effect, then there is no
longitudinal displacement at all.

Since the SL equations are homogeneous, the displacements $\Delta X^i=
X^i_{(+)}-X^i_{(-)}$ can be arbitrarily rescaled. Only the ratio
\begin{equation}
{\cal R}_i=\frac{X^i_{(+)}}{X^i_{(-)}}
\end{equation}
is invariant under rescaling.

In the rest of this paper we will use the language of quantum mechanics (QM)
for the transverse problem, making use of the mathematical similarity of
Sturm-Liouville problem and the 1-dimensional Schr\"odinger equation. After
renaming our variables as
\begin{equation}
\label{GWQM}
U\to x,\qquad X^1\to \psi,\qquad K(U)\to q(x),
\end{equation}
we see that we have to solve the 1-dimensional Schr\"odinger equation with zero
energy:
\begin{equation}
\label{SLeqn1}
-\psi^{\prime\prime}(x)+q(x)\psi(x)=0
\end{equation}
and similarly
\begin{equation}
-\psi^{\prime\prime}(x)-q(x)\psi(x)=0
\end{equation}
if we now identify $\psi(x)$ with $X^2(U)$. In this problem the potential
$q(x)$, corresponding to the profile of the gravitational wave, is well
localized.

The zero-energy solutions with DM boundary conditions
\begin{equation}
\lim_{x\to\pm\infty} \psi(x)=\psi_{(\pm)}={\rm const.}
\end{equation}
are called \lq\lq half-bound (HB)'' states in QM. They are not normalizable but
bounded: they are halfway between solutions of the differential equation that
blow up at infinity and proper bound states. They contribute by $1/2$ to the
number of bound states in Levinson's theorem \cite{Swan}.

Here our challenge is to find potentials $q(x)$ which have HB solutions. For
our physical problem with 2 transverse dimensions and linearly polarized
gravitational waves  we require that both the potential $q(x)$ and its negative
$-q(x)$ have HB solutions.

To meet the challenge, we will use a systematic approach based on the
techniques of Supersymmetric Quantum Mechanics (SUSY QM)
\cite{Dutt:1986va}. We will use SUSY QM
supplemented with shape invariance to completely solve the problem of some
2-parameter potentials which have (in addition to their set of true bound
states) HB states.
Moreover, changing the parameters appropriately, we can construct in the same
family a second potential, which is the exact opposite of the first and also has
HB solution.

%%%%%%%%%%%%%%%%%%%%%%
%%%%%%%%%%%%%%%%%%%%%%

\section{SUSY QM and DM effect}
\label{SUSYDM}

\newcommand{\ld}{L^\dagger}

\noindent
In this section we will apply the powerful technique of SUSY quantum mechanics
supplemented by shape invariance \cite{Dutt:1986va} to systematically generate
families of potentials with the desired behaviour: such potentials $q(x)$ that
both $q(x)$ itself and its negative $-q(x)$ possess HB solutions. First we
recall the two main ingredients of SUSY QM: the pair of factorized potentials
and shape invariance. These ingredients are, of course, well known; our aim
here is to keep the paper self-contained.

\subsection{Factorized Hamiltonians}

\noindent
The starting point is a pair of first-order differential operators
\begin{equation}
L=\frac{{\rm d}}{{\rm d}x}+W(x),\qquad
\ld=-\frac{{\rm d}}{{\rm d}x}+W(x),\qquad
\end{equation}
where $W(x)$ is some smooth \lq\lq superpotential''.

We define the factorized Hamiltonians
\begin{equation}
H_1=\ld L=-\frac{{\rm d}^2}{{\rm d}x^2}
+V_1(x),\qquad\quad V_1(x)=W^2(x)-W^\prime(x)
\end{equation}
and
\begin{equation}
H_2=L\ld =-\frac{{\rm d}^2}{{\rm d}x^2}
+V_2(x),\qquad\quad V_2(x)=W^2(x)+W^\prime(x).
\end{equation}

By construction, the two Hamiltonians have (almost) identical spectrum. If $f$
is an eigenfunction of $H_1$ with energy eigenvalue $E$ then we define the $H_2$
eigenfunction $g$ (with the same energy) as
\begin{equation}
g=Lf,\qquad\quad H_1f=Ef.
\label{ftog}
\end{equation}
Indeed,
\begin{equation}
H_2g=L\ld Lf=LH_1f=LEf=Eg.
\end{equation}
Conversely, from the $H_2$ eigenfunction $g$ we can construct $f$ as
\begin{equation}
f=\ld g,\qquad\quad H_2g=\hat Eg
\label{gtof}
\end{equation}
and find
\begin{equation}
H_1f=\ld L\ld g=\ld H_2g=\ld\hat Eg=\hat Ef.
\end{equation}
The only exception is the zero mode
\begin{equation}
Lf_0=0.
\end{equation}
For this eigenfunction, $H_1f_0=0$
but since the corresponding $g_0$ vanishes $E=0$ is not an eigenvalue of $H_2$.

The ground state can be calculated using the formula
\begin{equation} 
f_0(x)=\exp\Big\{-\int_0^x W(y){\rm d}y\Big\}.
\end{equation}
We note that in QM we are interested in normalizable wave functions and
require $f(x), g(x)\to0$ as $\vert x\vert\to\infty$.

Here we are interested in the application of this structure to GW physics:
We single out one of the Hamiltonians, $H_1$, and re-interpret the relation
\begin{equation}
H_1f=Ef
\end{equation}
as
\begin{equation}
-\psi^{\prime\prime}+q\psi=0,
\end{equation}
where $\psi=f$ is playing the role of an HB solution (in GW language a transverse
coordinate $X^i$ with DM behaviour) and
\begin{equation}
q(x)=V_1(x)-E
\label{q}
\end{equation}
is the wave profile in GW language. Of course, now we have to make sure that
for $\vert x\vert\to\infty$
\begin{equation}
q\to0\ \ {\rm fast\ enough},\qquad\quad {\rm and}\qquad\quad
\psi\to{\rm const.}\not=0,
\end{equation}
so that it obeys the DM condition (\ref{Neumann}).

\subsection{Shape invariance}

\noindent
A further assumption makes the problem completely and explicitly solvable. This
extra requirement is called \lq\lq shape invariance''.
Assume the superpotential $W=W(x,A)$ depends on a parameter $A$ and the pair
of partner potentials $V_{1,2}(x,A)$ are related by
\begin{equation}
V_2(x,A)=V_1(x,a(A))+R(A),
\end{equation}
i.e., the second Hamiltonian, apart from a constant shift $R(A)$, is the same
as the first, at a transformed value ($A\longrightarrow a(A)$) of the parameter.
Here $a(A)$ and $R(A)$ are given functions of the parameter $A$.

The eigenfunctions and eigenvalues are related as
\begin{equation}
g(x,A)=f(x,a(A)),\qquad \hat E(A)=E(a(A))+R(A).
\end{equation}
Combining this relation with (\ref{gtof}) we have
\begin{equation}
\tilde f(x,A)=\ld(x,A) g(x,A)=\ld(x,A)f(x,a(A)),\qquad
\tilde E(A)=E(a(A))+R(A).
\end{equation}
Thus, for shape invariant SUSY QM, from a given eigenfunction and eigenvalue
$f(x,A)$ and $E(A)$ we can construct a new eigenfunction and eigenvalue
$\tilde f(x,A)$, $\tilde E(A)$ by  the above formulas.

Repeating this step again and again, we can find the complete solution of the
$H_1$ problem. We start from the ground state
\begin{equation} 
f_0(x,A)=\exp\Big\{-\int_0^x W(y,A){\rm d}y\Big\},\qquad E_0(A)=0.
\end{equation}
Then we calculate, step by step
\begin{equation}
\begin{split}
f_1(x,A)&=\ld(x,A)f_0(x,a(A)),\qquad\quad E_1(A)=R(A),\\
f_2(x,A)&=\ld(x,A)f_1(x,a(A)),\qquad\quad E_2(A)=E_1(a(A))+R(A),\\
f_3(x,A)&=\ld(x,A)f_2(x,a(A)),\qquad\quad E_3(A)=E_2(a(A))+R(A),\\
\end{split}
\end{equation}
and so on.

%%%%%%%%%%%%%%%%%%
%%%%%%%%%%%%%%%%%%
%%%%%%%%%%%%%%%%%%

\section{The Scarf II superpotential and HB solutions}
\label{newGW}

In this section we go beyond the results of \cite{Catak:2025vht}. We begin
with the same superpotential but find a family of new profiles with DM behaviour which generalize the previous examples. 

\subsection{Generalized Scarf potential}

We consider the concrete example derived from the Scarf II superpotential (see App. \ref{app1})
\begin{equation}
\label{ScarfIIW}
W(x,A,B)=A\tanh x+\frac{B}{\cosh x},
\end{equation}
where $B$ is a second parameter, which is kept unchanged in the shape invariance
transformations. Calculating the partner potentials
\begin{equation}
\begin{split}
V_1(x,A,B)&=A^2+\frac{B^2-A^2-A}{\cosh^2 x}+\frac{(2A+1)B\sinh x}{\cosh^2 x},\\
V_2(x,A,B)&=A^2+\frac{B^2-A^2+A}{\cosh^2 x}+\frac{(2A-1)B\sinh x}{\cosh^2 x},
\end{split}
\end{equation}
we see that
\begin{equation}
\label{actshapein}
V_2(x,A,B)=V_1(x,A-1,B)+2A-1,
\end{equation}
i.e., there is shape invariance with
\begin{equation}
a(A)=A-1,\qquad\quad R(A)=2A-1.
\end{equation}
For this simple relation it is not difficult to show that
\begin{equation}
E_k(A)=2kA-k^2.
\end{equation}
We single out $V_1$ and start building the tower of eigenfunctions as explained previously. The
ground state is
\begin{equation}
f_0(x,A,B)=\frac{\gamma(x,B)}{\cosh^A x},\qquad \gamma(x,B)
=\exp\{-B\arctan(\sinh x)\}.
\end{equation}
Asymptotically, for $\vert x\vert\to\infty$, $f_0$ is exponentially small for
$A>0$ and
\begin{equation}
f_0(\pm\infty,0,B)=\exp\Big\{\mp\frac{B\pi}{2}\Big\}.
\end{equation}
In the following we suppress the $x, B$ dependence for clarity (unless absolutely
necessary). We build
\begin{equation}
\label{Scarfgeos}
\begin{split}
f_1(A)&=\ld(A)f_0(A-1),\\
f_2(A)&=\ld(A)f_1(A-1)=\ld(A)\ld(A-1)f_0(A-2),\\
f_3(A)&=\ld(A)f_2(A-1)=\ld(A)\ld(A-1)\ld(A-2)f_0(A-3),\\
\vdots\\
f_k(A)&=\ld(A)\ld(A-1)\dots\ld(A+1-k)f_0(A-k).
\end{split}
\end{equation}
The corresponding wave profile (\ref{q}) is
\begin{equation}
q_k(x,A,B)=V_1(x,A,B)-2kA+k^2=(A-k)^2+\frac{B^2-A^2-A}{\cosh^2 x}+
\frac{(2A+1)B\sinh x}{\cosh^2 x}.
\end{equation}
It is clear that $q_k$ is exponentially small asymptotically only if
\begin{equation}
A=n \ ({\rm integer}),\qquad\quad{\rm and}\qquad\quad k=n.
\end{equation}
In this case the wave profile is sandwich-like
\begin{equation}
q(x,n,B)=\frac{B^2-n^2-n}{\cosh^2 x}+\frac{(2n+1)B\sinh x}{\cosh^2 x}
\label{pot}
\end{equation}
and the corresponding HB wave function is
\begin{equation}
\psi(x,n,B)=f_n(n)=\ld(n)\ld(n-1)\dots\ld(1)\gamma.
\label{HBw}
\end{equation}
We can now compute the asymptotic values
\begin{equation}
\label{asympwaves}
\psi(\infty,n,B)=n!\exp\Big\{-\frac{B\pi}{2}\Big\},\qquad\quad
\psi(-\infty,n,B)=(-1)^nn!\exp\Big\{\frac{B\pi}{2}\Big\}.
\end{equation}
Because the HB wave function can be arbitrarily rescaled, only the ratio
\begin{equation}
\label{asympscale}
{\cal R}(n,B)=\frac{\psi(\infty,n,B)}{\psi(-\infty,n,B)}=(-1)^n
\exp\{-B\pi\}
\end{equation}
is invariant. We emphasize that (\ref{asympscale}) is derived without computing the actual geodesics. The knowledge of the superpotential (\ref{ScarfIIW}) is enough to extract information about DM. 

Our considerations include the special cases of the P\"oschl-Teller and Scarf
potentials studied earlier \cite{Zhang:2024tey,Zhang:2025lxs,Catak:2025vht}.
\begin{equation}
\label{PT}
q_{\rm PT}(x,n)=q(x,n,0)=-\frac{n(n+1)}{\cosh^2 x},
\end{equation}
\begin{equation}
q_{\rm Scarf}(x,n)=q(x,n,\pm\sqrt{n(n+1)})=
\pm\frac{(2n+1)\sqrt{n(n+1)}\sinh x}{\cosh^2 x}.
\end{equation}

\begin{figure}[htbp]
\centering
\includegraphics[width=\textwidth]{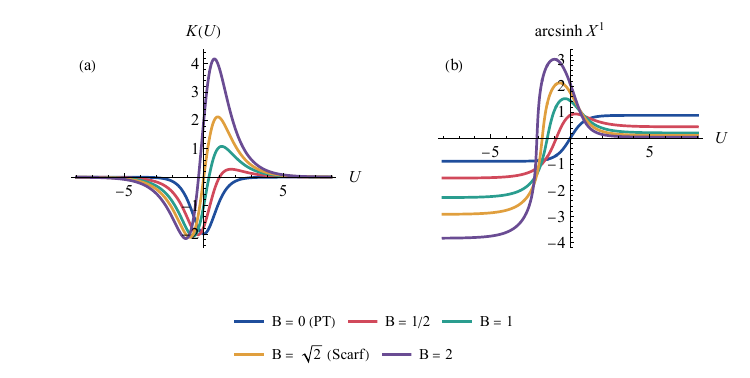}
\caption{(a) The wave profile $K(U)=q(U,1,B)$ for several values of $B$; $B=0$ and $B=\sqrt2$ give the P\"oschl-Teller and Scarf profiles. (b) The corresponding geodesics $X^1$, plotted as ${\rm arcsinh}\,X^1$. All of them have vanishing velocity at both ends.}
\label{figfamily}
\end{figure}

For $n=1$, the family (\ref{pot}) interpolates between these two cases, see Fig.~\ref{figfamily}.

\subsection{HB state wave functions}

Although it is possible to compute the DM effect (\ref{asympwaves}) and (\ref{asympscale}) without them, below we present the related HB states (\ref{HBw}) which correspond to our geodesics.

With the definition 
\begin{equation}
\psi(x,0,B)=\gamma(x,B),
\end{equation}
the first excited half-bound state becomes
\begin{equation}
\psi(x,1,B)=\ld(1)\gamma=-\gamma^\prime+W(1)\gamma=[W(0)+W(1)]\gamma=
\left(\tanh x+\frac{2B}{\cosh x}\right)\gamma.
\end{equation}
Following the same steps, the $n=2$ solution is found to be
\begin{equation}\
\begin{split}
\psi(x,&2,B)=\ld(2)\psi(x,1,B)=-[W^\prime(0)+W^\prime(1)]\gamma
+[W(0)+W(1)][-\gamma^\prime+W(2)\gamma]\\
&=\Bigg\{-[W^\prime(0)+W^\prime(1)]+[W(0)+W(1)][W(0)+W(2)]\Bigg\}\gamma\\
&=\Bigg\{2+\frac{4B^2-3}{\cosh^2 x}+\frac{8B\sinh x}{\cosh^2 x}\Bigg\}\gamma.
\end{split}
\end{equation}

%\subsubsection{Recursion relation}

We see that for $n=0,1$, and $2$ the wave function is of the form
\begin{equation}
\psi(x,n,B)={\cal P}_n(x,B)\gamma(x,B),
\label{Pn}
\end{equation}
where
\begin{equation}
{\cal P}_0=1,\qquad\quad {\cal P}_1=\tanh x+\frac{2B}{\cosh x},\qquad\quad
{\cal P}_2=2+\frac{4B^2-3}{\cosh^2 x}+\frac{8B\sinh x}{\cosh^2 x}.
\end{equation}
Starting from the Ansatz (\ref{Pn}) we calculate
\begin{equation}
\label{Psin}
\begin{split}
\psi(x,n+1,B)&=\left[-\frac{{\rm d}}{{\rm d}x}+W(n+1)\right]{\cal P}_n\gamma=
-{\cal P}_n^\prime\gamma-{\cal P}_n\gamma^\prime+W(n+1){\cal P}_n\gamma\\
&=\Big\{-{\cal P}_n^\prime+[W(0)+W(n+1)]{\cal P}_n\Big\}\gamma.
\end{split}
\end{equation}
This leads to the recursion relation
\begin{equation}
{\cal P}_{n+1}=-{\cal P}_n^\prime+\left[(n+1)\tanh x+\frac{2B}{\cosh x}\right]
{\cal P}_n.
\label{rec}
\end{equation}
Now it is easy to calculate the wave function (geodesic in GW language) for
higher $n$. For example, for $n=3$ we get
\begin{equation}
{\cal P}_3=6\tanh^3 x+\frac{36B\sinh^2 x+(36B^2-9)\sinh x+8B^3-10B}{\cosh^3 x}.
\end{equation}

\begin{figure}[htbp]
\centering
\includegraphics[width=0.7\textwidth]{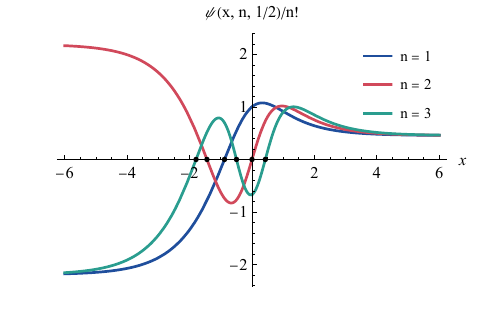}
\caption{The HB wave functions $\psi(x,n,B)/n!$ for $n=1,2,3$ and $B=1/2$. The state with index $n$ has $n$ nodes (dots).}
\label{fignodes}
\end{figure}

The meaning of the quantum number $n$ is that the corresponding HB wave
function has exactly $n$ nodes. This is shown in appendix \ref{app2} starting
from the recursion relation (\ref{rec}); see also Fig.~\ref{fignodes}.

\subsection{$\{q,-q\}$ pairs}
\label{31GW}

So far we have established the following. The potential (\ref{pot}) possesses
HB solution and this solution can be easily calculated using the Ansatz
(\ref{Pn}) and the recursion relation (\ref{rec}). Translating this into GW
language, we have found wave profiles with analytically given DM solutions
in 1 transverse direction (half-DM). The problem is parametrized in terms of
an integer ($n$) and a continuous parameter ($B$).

Now the question arises whether it is possible with this method to find full DM
solutions in 2 transverse directions. For linearly polarized waves this
requires finding a pair of $\{q,-q\}$ profiles such that both have HB solutions
simultaneously. In our language, the question is whether it is possible to find two
pairs of parameters $(n,B)$ and $(m,\tilde B)$ in (\ref{pot}) such that
\begin{equation}
q(x,n,B)=-q(x,m,\tilde B).
\end{equation}
The answer is positive. We have to satisfy two equations
\begin{equation}
B^2-n^2-n=m^2+m-\tilde B^2,\qquad\quad (2n+1)B=-(2m+1)\tilde B.
\end{equation}
It is easy to see that there is a solution for any two positive integers $n$
and $m$:
\begin{equation}
\label{BtildeB}
B=(m+1/2)Q,\quad \tilde B=-(n+1/2)Q,\quad
Q=\pm\sqrt{\frac{n(n+1)+m(m+1)}{n(n+1)+m(m+1)+1/2}}.
\end{equation}

The $n=m$ cases are Scarf potentials, all other $n\not=m$ solutions are new.  

For instance, choosing $n=1$ and $m=2$ leads to the values 
$B =  \frac{10}{\sqrt{17}}$ and $ \tilde{B} =  -\frac{6}{\sqrt{17}}$. 
Inverting (\ref{GWQM}), this allows for a $3+1$ dimensional GW profile (\ref{linpol})     
\begin{equation}
K(U) = \frac{66}{17} \sech^2 U +  \frac{30}{\sqrt{17}} \sech U \tanh U . 
\end{equation}
The geodesic equations of the transverse plane (\ref{trans12}) are solved as
\begin{subequations}
\label{n1m2}
\begin{align}
X^1(U) &=  \Big( \tanh U + \frac{20}{\sqrt{17}} \sech U  \Big) e^{-  \frac{10}{\sqrt{17}} \arctan(\sinh U)} , \\
X^2(U) &=\left(   - \frac{48}{\sqrt{17}} \sech U \tanh U + \frac{93}{17}  \sech^2 U +2\right)     e^{\frac{6}{\sqrt{17}} \arctan(\sinh U)}  . 
\end{align}
\end{subequations}
The DM effects for both transverse coordinates can be calculated readily from (\ref{asympwaves}) and (\ref{asympscale}) as
\begin{equation}
{\cal R}_1 = - e^{- \frac{10\pi }{\sqrt{17}}}, \qquad 
{\cal R}_2 =    e^{ \frac{6\pi }{\sqrt{17}}}.
\end{equation}

Similarly, we can create another linearly polarized GW with $n=3$ and $m=1$. This time we find another profile with $B= 3 \sqrt{\frac{7}{29}}$ and $\tilde{B} = -7 \sqrt{\frac{7}{29}}$. The solutions of the geodesic equations (\ref{trans12}) yield 
\begin{equation}
{\cal R}_1 = - e^{- 3\pi  \sqrt{\frac{7}{29}}}, \qquad 
{\cal R}_2 =  - e^{  7\pi  \sqrt{\frac{7}{29}}}.
\end{equation}
Further examples are listed in the next section.

\begin{figure}[htbp]
\centering
\includegraphics[width=\textwidth]{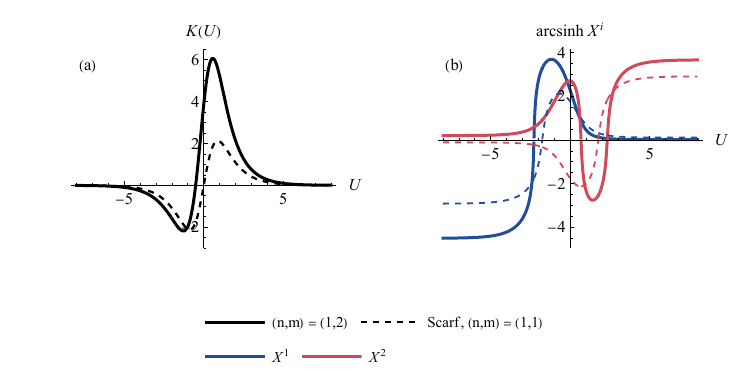}
\caption{(a) The profile $K(U)$ of the $(n,m)=(1,2)$ wave (solid) and of the Scarf wave $(n,m)=(1,1)$ (dashed). (b) The transverse geodesics $X^1$ and $X^2$ of the two waves, plotted as ${\rm arcsinh}\,X^i$; for the $(1,2)$ wave they are given in (\ref{n1m2}).}
\label{figvacuum}
\end{figure}

The $(n,m)=(1,2)$ wave is compared with the Scarf wave $(n,m)=(1,1)$ in Fig.~\ref{figvacuum}. The Scarf profile is odd in $U$ and its geodesics are related by $X^2(U)=-X^1(-U)$ \cite{Zhang:2025lxs}, whereas the new profile has no definite parity. The geodesic $X^1$ has one half-wave and $X^2$ has two.

%%%%%%%%%%%%%%%%%%%%
%%%%%%%%%%%%%%%%%%%%

\section{Conclusion}
\label{conc}

In this paper, we go beyond our previous work and create new $3+1$ dimensional GWs with analytic DM solutions in both transverse directions.  Our starting point is the Scarf II hyperbolic superpotential (\ref{ScarfIIW}) but we have a novel and more general construction where the Scarf GW \cite{Zhang:2025lxs, Catak:2025vht} is only a particular case. It is remarkable that we can compute DM via (\ref{asympscale}) even without deriving the actual geodesics.  Yet, we provide a generic recursion relation for them (\ref{rec}) to highlight the integrability of the system. 
Unlike the Scarf wave, the new profiles have no definite parity; see Fig.~\ref{figvacuum}.

In our Table \ref{table4d}, we present some of our results in a compact form. 

\begin{table}[htbp]
\caption{New $3+1$ dimensional GWs together with their DM values for both $X^i$.}
\centering
\renewcommand{\arraystretch}{1.3}
\begin{tabular}{c c c c c l}
\hline\hline
$(n,m)$ & $B$ & $\tilde{B}$ & ${\cal{R}}_1$ & ${\cal{R}}_2$ & \\ [0.5ex]
\hline
$(1,1)$ & $\sqrt{2}$ & $-\sqrt{2}$ & $-e^{-\sqrt{2} \pi}$ & $-e^{\sqrt{2}\pi}$ & Scarf  \\
$(1,2)$ & $\frac{10}{\sqrt{17}}$ & $ -\frac{6}{\sqrt{17}}$ & $- e^{- \frac{10\pi }{\sqrt{17}}}$ & $  e^{ \frac{6\pi }{\sqrt{17}}} $ & \\
$(2,2)$ & $\sqrt{6}$ & $-\sqrt{6}$ & $e^{-\sqrt{6}\pi}$ & $e^{\sqrt{6}\pi}$ & Scarf \\
$(3,1)$ & $3 \sqrt{\frac{7}{29}}$ & $ -7 \sqrt{\frac{7}{29}}$ & $- e^{- 3\pi  \sqrt{\frac{7}{29}}}$ & $- e^{  7\pi  \sqrt{\frac{7}{29}}}$ & \\
$(3,2)$ & $\frac{15}{\sqrt{37}}$ & $-\frac{21}{\sqrt{37}}$ & $-e^{-\frac{15\pi}{\sqrt{37}}}$ & $e^{\frac{21\pi}{\sqrt{37}}}$ & \\[1ex]
\hline
\end{tabular}
\label{table4d}
\end{table}
Further results can be generated by choosing different sets for $(n,m)$ and computing the associated parameters (\ref{BtildeB}) and DM effects (\ref{asympscale}). 

The analysis in Appendix \ref{app1} shows that no other superpotential linear in $A$ with $a(A)=A-1$ gives a sandwich wave. In addition, we identified the half waves in \cite{Zhang:2024uyp, Zhang:2024tey} with the nodes of the wave function explicitly in our Appendix \ref{app2}. 

The method of SUSY QM helps us to create analytically solvable GW profiles in $3+1$ dimensions. The more common way is to compute DM numerically. We wonder whether approximation methods within SUSY, like WKB, can help us in that manner and hope these combined approximations yield more realistic wave profiles.
We also would like to understand whether there are methods other than SUSY to derive novel GW profiles with an analytically computable DM effect. It would also be interesting to understand the role of scattering matrices and Levinson's theorem in the context of the DM problem. One may also question whether it is possible to extend (\ref{Wansatz}) so that new profiles with DM solutions can be generated or not. Those questions are reserved for a follow-up study.

%%%%%%%%%%%%%%
%%%%%%%%%%%%%%

\appendix
\section{Shape invariance and Riccati equation}
\label{app1}

In this section we show that within the linear ansatz (\ref{Wansatz}) below,
the only superpotential leading to shape invariance with the simple
transformation rule (\ref{simtrans}) is the Scarf II superpotential
(\ref{ScarfIIW}) used in this paper. 
 
We start with the following ansatz for the superpotential.
\begin{equation}
\label{Wansatz}
W(x)=A\,r(x)+s(x).
\end{equation}
Here $r(x)$ and $s(x)$ are some functions and we require shape invariance with
\begin{equation}
a(A)=A-1.
\label{simtrans}
\end{equation}
Expanding the resulting equation
\begin{equation}
V_2(A)=V_1(A-1)+R(A)
\end{equation}
we find
\begin{equation}
(2A-1)(r^2+r^\prime)+2(s^\prime+rs)=R(A).
\end{equation}
We see that $R(A)$ must be linear in $A$ and we parametrize it with some constants $z$, $y$ as
\begin{equation}
R(A)=(2A-1)z+2y.
\end{equation}
This results in the requirements
\begin{equation}
\label{rsreq}
r^2+r^\prime=z,\qquad\quad s^\prime+rs=y.
\end{equation}
The Riccati equation satisfied by $r$ can be linearized by the substitution
\begin{equation}
r=\frac{\rho^\prime}{\rho},
\end{equation}
where $\rho$ satisfies
\begin{equation}
\rho^{\prime\prime}=z\rho.
\end{equation}
The function $\rho$ is also the integrating factor of the second equation in (\ref{rsreq}), whose general solution is
\begin{equation}
s=\frac{1}{\rho}\Big(y\int^x\rho(\tilde x)\,{\rm d}\tilde x+B\Big),
\end{equation}
where $B$ is an integration constant.

If the parameter $z$ is zero or negative, then the solution for $\rho$ is linear or trigonometric, resulting in a singular $r$ function. Therefore we concentrate on the case $z=\kappa^2>0$ with non-singular solutions corresponding to
\begin{equation}
\rho=\hat\rho\cosh\kappa(x-\hat x)\qquad{\rm or}\qquad \rho=\hat\rho\,e^{\pm\kappa x}.
\end{equation}
Rescaling and shifting the independent variable $x$, we can bring $r(x)$ to the form
\begin{equation}
r(x)=\tanh x\qquad{\rm or}\qquad r(x)=\pm1.
\end{equation}
The corresponding solution for the function $s(x)$ becomes
\begin{equation}
s(x)=y\tanh x+\frac{B}{\cosh x}\qquad{\rm or}\qquad s(x)=\pm y+Be^{\mp x},
\end{equation}
where $B$ is an integration constant and if we also shift the shape parameter $A$ as
\begin{equation}
\label{Ashift}
\tilde A=A+y
\end{equation}
then the energy correction takes the standard form
\begin{equation}
R(\tilde A)=2\tilde A-1
\end{equation}
and we conclude that the only possibilities for the superpotential are the Scarf II studied in this paper
\begin{equation}
W=\tilde A\tanh x+\frac{B}{\cosh x}
\end{equation}
and a degenerate solution
\begin{equation}
W=\pm\tilde A+Be^{\mp x}.
\end{equation}
The latter is called the Morse potential \cite{Dutt:1986va} and it is not acceptable physically since it blows up at either $+\infty$ or at $-\infty$.

For the Scarf II superpotential $\rho=\cosh x$ and, after the shift (\ref{Ashift}), the ground state reads
\begin{equation}
f_0(x,A,B)=\rho^{-A}\exp\Big\{-B\int_0^x\frac{{\rm d}\tilde x}{\rho(\tilde x)}\Big\}=\frac{\gamma(x,B)}{\cosh^Ax},
\end{equation}
where $\rho^{-A}=f_0(x,A,0)$ is the P\"oschl-Teller ground state.
%%%%%%%%%%%%
%%%%%%%%%%%%

\section{Quantization of the nodes}
\label{app2}

Here, we show that the half waves of DM \cite{Zhang:2024uyp, Zhang:2024tey, Zhang:2025lxs} correspond to the nodes of the related half-bound states.
Firstly, we observe that ${\cal P}_n$ (\ref{Pn}) is of the form
\begin{equation}
{\cal P}_n=\frac{q_n(\sinh x)}{(\cosh x)^n},
\end{equation}
where $q_n$ is a polynomial of degree $n$. Introducing
\begin{equation}
t=\sinh x\qquad\quad{\rm and}\qquad\quad b=2B
\end{equation}
for simplicity, the recursion relation in terms of $q_n$ reads
\begin{equation}
q_{n+1}=-(t^2+1)q_n^\prime+[(2n+1)t+b]q_n.
\label{recu}
\end{equation}
We see that the leading term of $q_n$ is $n!t^n$.

The first few polynomials are
\begin{equation}
q_0=1\qquad q_1=t+b\qquad q_2=-1+2t^2+b^2+4bt
\end{equation}
and
\begin{equation}
q_3=6t^3+18bt^2+9(b^2-1)t+b(b^2-5).
\end{equation}
We observe that
\begin{equation}
\begin{split}
q_1^\prime&=1=q_0,\\
q_2^\prime&=4t+4b=4q_1,\\
q_3^\prime&=18t^2+36bt+9(b^2-1)=9q_2.
\end{split}
\end{equation}
We can prove by induction that in general
\begin{equation}
q_k^\prime=k^2q_{k-1}.
\label{derqk}
\end{equation}
Let us assume that we have already proved (\ref{derqk}) for $k=1,2,\dots,n$. Then
\begin{equation}
\begin{split}
&q_{n+1}^\prime=-(t^2+1)q_n^{\prime\prime}-2tq_n^\prime+(2n+1)q_n+[(2n+1)t+b]
q_n^\prime\\
&=-(t^2+1)q_n^{\prime\prime}+[(2n-1)t+b]q_n^\prime+(2n+1)q_n
\end{split}
\end{equation}
and using (\ref{derqk}) for $k=n$ this becomes
\begin{equation}
n^2\left\{-(t^2+1)q_{n-1}^\prime+[(2n-1)t+b]q_{n-1}\right\}+(2n+1)q_n,
\end{equation}
which can be simplified, using the recursion relation (\ref{recu}),
\begin{equation}
n^2 q_n+(2n+1)q_n=(n+1)^2 q_n.
\end{equation}

The HB wave function
\begin{equation}
\psi(x,n,B)=\frac{q_n(\sinh x)}{(\cosh x)^n}\gamma(x,B)
\end{equation}
has nodes where the $n^{\rm th}$ degree polynomial $q_n(t)$ has zeros.
$q_1(t)$ is linear and always has 1 zero. The 2 zeros of $q_2(t)$ are
\begin{equation}
t_{1,2}=-b \pm\sqrt{\frac{b^2+1}{2}}.
\end{equation}
We can prove that all $q_k$ have precisely $k$ real zeros and therefore 
the HB wave function $\psi(x,n,B)$ has $n$ nodes. Assume we have already
proved the above fact for $k=1,2,\dots,n$. Then we can prove that the number
of real zeros is exactly $n+1$ also for $q_{n+1}$.

Let the $n$ zeros of $q_n$ be $t_1<t_2<\dots <t_n$. Then because of the
relation (\ref{derqk}) $q_{n+1}$ has $n$ local extrema:
\begin{equation}
q_{n+1}^\prime(t_\alpha)=0,\qquad \alpha=1,2\dots,n
\end{equation}
Let us assume now that $n$ is odd. In this case the signs of the derivatives
of $q_n$ at its zeros are
\begin{equation}
q_n^\prime(t_1)>0,\quad q_n^\prime(t_2)<0,\dots,q_n^\prime(t_n)>0.
\end{equation}
Using the recursion relation (\ref{recu}) we see that the signs of the
polynomial $q_{n+1}$ at its local extrema are as follows
\begin{equation}
q_{n+1}(t_1)<0,\quad q_{n+1}(t_2)>0,\dots,q_{n+1}(t_n)<0.
\end{equation}
This means that there must be a zero between $t_1$ and $t_2$, between $t_2$
and $t_3$ and so on. There are $n-1$ zeros between $t_1$ and $t_n$. Finally,
there are 2 further zeros for $t<t_1$ and $t>t_n$ since $q_{n+1}$ is even
and the leading term is positive. In total $q_{n+1}$ has $n+1$ zeros.

The consideration for the case $n$ even is completely analogous.
The HB wave functions for $n=1,2,3$, and their nodes are shown in Fig.~\ref{fignodes}.

\vspace{0.5cm}

\textbf{Acknowledgments :}  \\
 PMZ was partially supported by the National Natural Science Foundation of China (Grant No. 12375084). 
ME is supported by the Scientific and Technological Research Council of Turkey (T\"UBITAK), grant number 125F021. MM thanks Masahito Yamazaki for his hospitality at the Kavli Institute for the Physics and Mathematics of the Universe, where part of this work was carried out during a visit supported by IBM-UTokyo-sponsored research.
JB, PAH and PMZ thank İstanbul Bilgi University for hospitality and the TÜBİTAK 2221 programme for financial support.
JB was partially supported by the NKFIH research grant K134946.
JB also thanks Sun Yat-sen University, Zhuhai, for hospitality.

%\bibitem{Barton}
%G.~Barton,
%``Levinson's theorem in one dimension: heuristics,''
%J. Phys. A \textbf{18} (1985), 479.

%\bibitem{Kiers}
%K.~A.~Kiers and W.~van Dijk,
%``Scattering in one dimension: The coupled Schr\"odinger equation,
%threshold behaviour and Levinson's theorem,''
%J. Math. Phys. \textbf{37} (1996), 6033
%[arXiv:quant-ph/9608032].
% additional cites

\end{document}